\documentclass[runningheads]{llncs}

\usepackage[T1]{fontenc}
\usepackage[utf8]{inputenc}
\usepackage{amsmath,amssymb,amsfonts}
\usepackage{graphicx}
\usepackage{textcomp}
\usepackage{xcolor}
\usepackage{booktabs}
\usepackage{multirow}
\usepackage[hidelinks]{hyperref}
\usepackage{tikz}
\usepackage{pgfplots}
\pgfplotsset{compat=1.17}
\usetikzlibrary{
 shapes.geometric,
 arrows.meta,
 positioning,
 calc,
 fit,
 backgrounds,
 decorations.pathreplacing,
 decorations.markings,
 patterns,
 shadows,
 matrix,
 chains
}
\usepackage{subcaption}
\usepackage{siunitx}
\usepackage{listings}
\usepackage{algorithm}
\usepackage{algorithmic}
\usepackage[protrusion=true,expansion=false]{microtype}

\definecolor{pla_color}{HTML}{2196F3}
\definecolor{petg_color}{HTML}{4CAF50}
\definecolor{abs_color}{HTML}{FF9800}
\definecolor{intentblue}{HTML}{1565C0}
\definecolor{intentteal}{HTML}{00897B}
\definecolor{intentorange}{HTML}{E65100}
\definecolor{intentpurple}{HTML}{6A1B9A}
\definecolor{intentgreen}{HTML}{2E7D32}

\begin{document}


\title{Intent-Driven Strength Optimization of FDM Printed Parts Using Experimental Data and Machine Learning}
\titlerunning{Intent-Driven Strength Optimization of FDM Parts}

\author{Namai Chandra\inst{1,2}\orcidID{0009-0005-4610-8396} \and Manohar Mahato\inst{1}\orcidID{0000-0002-7714-3320} \and Khojeshwar Sharma\inst{1}}
\authorrunning{N. Chandra et al.}

\institute{Department of Design,\\
Netaji Subhas University of Technology, New Delhi, India\\
\email{namaimailm@gmail.com}, \email{manoharmahato@gmail.com} \and
Indian Institute of Technology Madras, Chennai, India}

\maketitle


\begin{abstract}
Fused deposition modeling (FDM) is widely adopted for prototyping and increasingly for functional, load-bearing parts. Yet slicing tools expose fabrication parameters such as infill density, wall count and pattern, leaving designers to translate a target failure load into suitable settings through trial and error. This work investigates whether experimentally grounded machine learning can bridge this intent-to-fabrication gap. A three-point bending campaign yields 128 paired measurement means across PLA, PETG and ABS under variation of infill density, wall count, pattern and layer height; interpolation and augmentation expand these to a dataset of 772 records. The \mbox{\textbf{Dimensionless Ratio (DR)}} normalises apparent flexural stress by a material reference strength, enabling comparison within the tested beam geometry. \textbf{IntentNet}, a Transformer model with 156,869 parameters, yields a DR $R^2$ of 0.9952 and a DR mean absolute percentage error of 1.69\% on the expanded dataset's record-level test partition. Of the 116 test rows, 110 share a slicing configuration with the training data. An inverse module ranks filament-efficient configurations for a designer-specified target load. Practitioner input motivates the interface, with planned Cura integration connecting mechanical intent to slicing settings. The findings demonstrate an inspectable workflow combining physical measurements, predictive modelling and inverse search.
\keywords{Fused Deposition Modeling \and Surrogate Modelling \and Inverse Design \and Mechanical Properties \and Design Support.}
\end{abstract}

\section{Introduction}
Fused deposition modeling (FDM) provides accessible fabrication with control over internal structure~\cite{ngo2018additive,gibson2021additive}. Mechanical response depends jointly on material, infill percentage and pattern, wall count and layer deposition~\cite{popescu2018fdm,ahn2002anisotropic}. Designers begin with a required load, whereas Cura and PrusaSlicer expose fabrication parameters and material estimates~\cite{ultimaker_cura,prusa_slicer}. Choosing a profile or increasing infill alone does not establish that a part will carry the intended load. The design problem is inverse: identify suitable settings from the requirement while making material trade-offs visible.

IntentNet combines a forward surrogate with an explicit search. The surrogate maps slicing variables to normalised bending response; the inverse module filters a finite grid by predicted load and ranks feasible settings by estimated material volume. The key contributions are:
{\small
\setlength{\leftmargini}{1.4em}
\begin{enumerate}
\setlength{\itemsep}{0pt}\setlength{\parskip}{0pt}\setlength{\parsep}{0pt}\setlength{\topsep}{2pt}
 \item \textbf{Dimensionless response:} a normalised apparent bending measure for comparing materials and slicing settings within the tested beam geometry.
 \item \textbf{Dataset:} paired bending tests across PLA, PETG and ABS, expanded to 772 records over the stated parameters.
 \item \textbf{Intent recommender:} a validated surrogate and inspectable inverse search mapping target load to ranked settings with lower estimated filament use.
 \item \textbf{Layer-height ablation:} quantified model sensitivity to layer height within the tested parameter range.
\end{enumerate}}
\section{Related Work}
\label{sec:related_work}
Experiments document anisotropy in printed ABS~\cite{ahn2002anisotropic} and process-dependent response in PLA and ABS~\cite{chacon2017additive,rodriguez2018mechanical}; Popescu et al.\ review these relationships~\cite{popescu2018fdm}. Material and nominal infill alone are therefore insufficient strength specifications. \"Oteyaka et al.\ compare Grid, Cross and Tri-hexagon infills~\cite{oteyaka2022effect}, supporting the study of pattern effects without establishing an optimal Honeycomb/Triangle choice here. Metamodelling offers several alternatives: Taguchi designs and response surfaces identify factor effects~\cite{mohamed2015optimization,camposeco2020optimization}; Gaussian processes provide probabilistic surrogates~\cite{rasmussen2006gaussian}; and ensembles and neural networks offer flexible mappings~\cite{goh2021review,qin2022research}. Model choice must balance complexity, interpretability and predictive performance on independent data. A lookup or piecewise-linear baseline is particularly relevant to interpolation-expanded data, where a network can reproduce the constructed surface. We compare linear, RBF support-vector, Random Forest and MLP surrogates; direct interpolation on withheld measured conditions remains a separate comparison. Inverse design seeks inputs for a specified response. Chen et al.\ use conditional generative models for inverse airfoil design~\cite{chen2021inverse}; our system searches an explicit FDM grid. This separates the inverse procedure from the choice of forward surrogate.

\section{Methodology}
\label{sec:methodology}
\subsection{Design Rationale and Practitioner Input}
\label{sec:background}
To ground the problem in practice, we conducted a pilot survey of 50 FDM practitioners, each with at least five completed prints. Respondents reported that approximately 65\% of their prints were structural or load-bearing, the remainder being aesthetic or non-structural parts, and that their work split between first-time prints and iterative re-prints involving successive CAD and slicer tweaks. A recurring pain point, even among experienced users, was the absence of a principled way to choose infill density, wall count and pattern for a given load-bearing target. This produced two opposite failure modes: over-specification, wasting filament and print time on parts far stronger than required, and under-specification, producing parts that failed the intended load and had to be reprinted. These observations motivate a first-time-right recommender mapping mechanical intent directly to slicing parameters, the role IntentNet plays here~\cite{song2021role,booth2017design}.

Participation was voluntary and anonymous, and no personally identifying information was recorded. The survey scopes the design problem and is not treated as validation; the evaluation in Sections~\ref{sec:experiments} and~\ref{sec:results} rests entirely on the bending measurements. Presenting ranked alternatives lets designers compare predicted load and material use while retaining the final choice. Explicitly flagging an unmet target, as in Algorithm~\ref{alg:inverse}, makes the need to revise the requirement or design visible before printing.

\subsection{Physical Measurements and Expanded Dataset}
\label{sec:data_collection}
Rectangular beams measured $L_0\times b\times h=100\times40\times10$~mm. The reported printing setup used a Creality K1 with a 0.4~mm nozzle, flat orientation and slicing in Cura. Table~\ref{tab:design_space} presents the five input parameters and dataset coverage. Honeycomb and Triangle are the recorded pattern labels; their selection does not establish optimality or equivalence between slicer implementations.

\begin{table}[t]
\centering
\caption{Slicing parameters and expanded-data coverage. The two subsets share 15 input configurations, so their pooled coverage is 243 distinct configurations. Record counts describe the expanded table; the physical campaign yields 128 paired means.}
\label{tab:design_space}
\small
\setlength{\tabcolsep}{4pt}
\begin{tabular}{p{0.25\linewidth}p{0.53\linewidth}r}
\toprule
Parameter & Levels & \\
\midrule
Material & PLA, PETG, ABS & \\
Infill density (\%) & 5, 10, 20, 30, \ldots, 100 & \\
Wall count & 2, 4, 6 & \\
Layer height (mm) & 0.12, 0.16, 0.20, 0.24 & \\
Infill pattern & Honeycomb, Triangle & \\
\midrule
Subset & Input configurations & Records\\
Main, 0.20~mm & $3\times11\times3\times2=198$ & 592\\
Layer-height slice & $3\times5\times4=60$ & 180\\
Pooled dataset & $198+60-15=243$ & 772\\
\bottomrule
\end{tabular}
\end{table}

Two separate specimens per measurement condition were each tested to failure once. Their peak loads were averaged, giving 128 measured means from 256 prints, not repeated loading of damaged specimens. The campaign covered 10--100\% infill at ten-percentage-point intervals across the three materials.

Material-wise infill interpolation and augmentation expanded the 128 means to 772 rows, including 644 derived records rather than additional physical tests. The 5\% rows fall below the stated measured range and are extrapolative. Small spacing between measured levels does not establish derived-value accuracy.

\subsection{Bending Response and Normalisation}
\label{sec:dr}
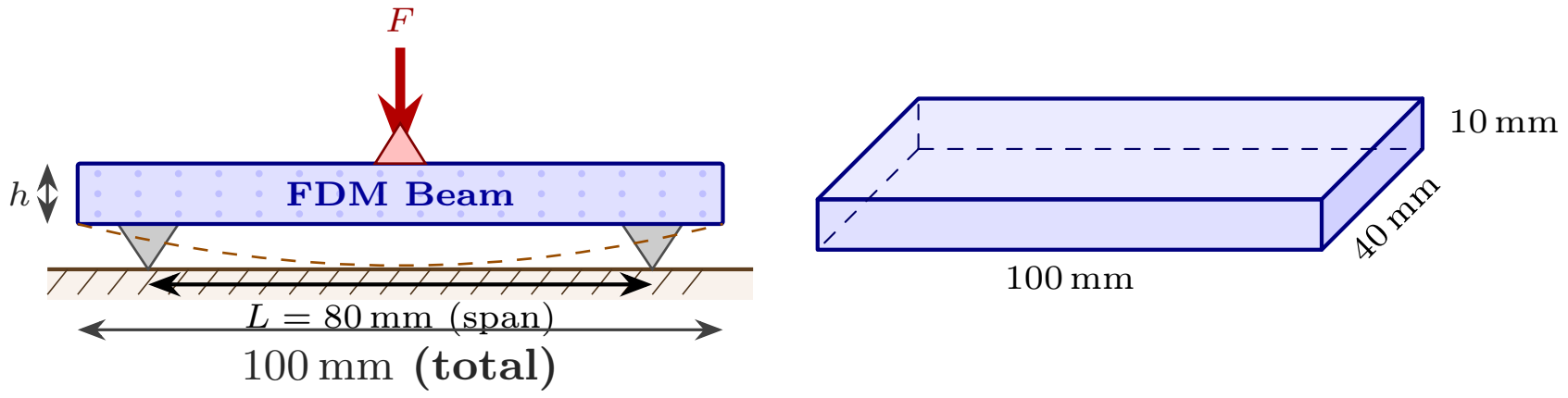
\begin{figure}[t]
\centering
\begin{minipage}[c]{0.58\linewidth}
\centering
\begin{tikzpicture}[scale=0.72]
 \fill[brown!10] (-3.5, -0.3) rectangle (3.5, 0);
 \draw[thick, brown!50!black] (-3.5, 0) -- (3.5, 0);
 \foreach \x in {-3.3,-3.0,...,3.3} {
 \draw[brown!40!black, line width=0.3pt] (\x, 0) -- (\x-0.2, -0.25);
 }

 \fill[gray!40, draw=gray!60!black, line width=0.5pt]
 (-2.5, 0) -- (-2.2, 0.45) -- (-2.8, 0.45) -- cycle;
 \fill[gray!40, draw=gray!60!black, line width=0.5pt]
 (2.5, 0) -- (2.2, 0.45) -- (2.8, 0.45) -- cycle;

 \fill[blue!12, draw=blue!50!black, line width=0.8pt, rounded corners=0.5pt]
 (-3.2, 0.45) rectangle (3.2, 1.05);

 \foreach \x in {-3.0,-2.6,...,3.0} {
 \foreach \y in {0.55, 0.75, 0.95} {
 \fill[blue!25] (\x, \y) circle (0.035);
 }
 }

 \node[font=\scriptsize\bfseries, color=blue!60!black] at (0, 0.75) {FDM Beam};

 \draw[{Stealth}-{Stealth}, thick] (-2.5, -0.15) -- (2.5, -0.15)
 node[midway, below, font=\scriptsize] {$L = \SI{80}{mm}$ (span)};

 \draw[{Stealth}-{Stealth}, color=black!75, line width=0.6pt] (-3.2, -0.6) -- (3.2, -0.6)
 node[midway, below, font=\footnotesize\bfseries, color=black!85] {\SI{100}{mm} (total)};

 \draw[{Stealth}-{Stealth}, color=black!75, line width=0.6pt] (-3.5, 0.45) -- (-3.5, 1.05)
 node[midway, left, font=\scriptsize\bfseries, color=black!85] {$h$};

 \draw[-Stealth, red!70!black, line width=2pt] (0, 2.2) -- (0, 1.15);
 \node[font=\scriptsize\bfseries, color=red!60!black, above] at (0, 2.2) {$F$};
 \fill[red!25, draw=red!50!black, line width=0.5pt]
 (-0.25, 1.05) -- (0, 1.45) -- (0.25, 1.05) -- cycle;

 \draw[dashed, orange!60!black, line width=0.5pt]
 (-3.2, 0.45).. controls (-1, -0.1) and (1, -0.1).. (3.2, 0.45);


\end{tikzpicture}
\end{minipage}%
\hfill
\begin{minipage}[c]{0.40\linewidth}
\centering
\hspace*{-2.2em}%
\begin{tikzpicture}[scale=0.36, line join=round, line cap=round]
  \def\Lb{10}
  \def\Wb{4}
  \def\Hb{1}
  \coordinate (A)  at (0,             0);
  \coordinate (B)  at (\Lb,           0);
  \coordinate (C)  at (\Lb+0.5*\Wb,   0.5*\Wb);
  \coordinate (D)  at (0.5*\Wb,       0.5*\Wb);
  \coordinate (E)  at (0,             \Hb);
  \coordinate (Fp) at (\Lb,           \Hb);
  \coordinate (Gp) at (\Lb+0.5*\Wb,   \Hb+0.5*\Wb);
  \coordinate (Hp) at (0.5*\Wb,       \Hb+0.5*\Wb);
  \fill[blue!8]  (E) -- (Fp) -- (Gp) -- (Hp) -- cycle;
  \fill[blue!18] (B) -- (C)  -- (Gp) -- (Fp) -- cycle;
  \fill[blue!12] (A) -- (B)  -- (Fp) -- (E)  -- cycle;
  \draw[thick, blue!50!black] (A) -- (B) -- (Fp) -- (E) -- cycle;
  \draw[thick, blue!50!black] (E) -- (Fp) -- (Gp) -- (Hp) -- cycle;
  \draw[thick, blue!50!black] (B) -- (C) -- (Gp);
  \draw[dashed, blue!40!black, line width=0.4pt] (D) -- (Hp);
  \draw[dashed, blue!40!black, line width=0.4pt] (D) -- (A);
  \draw[dashed, blue!40!black, line width=0.4pt] (D) -- (C);
  \node[font=\scriptsize] at ($(A)!0.5!(B)+(0,-0.55)$) {100\,mm};
  \node[font=\scriptsize, rotate=45] at ($(B)!0.5!(C)+(0.45,-0.35)$) {40\,mm};
  \node[font=\scriptsize, anchor=west] at ($(C)!0.5!(Gp)+(0.2,0.05)$) {10\,mm};
\end{tikzpicture}
\end{minipage}
\caption{Three-point bending test configuration (left) with an isometric view of the 100$\times$40$\times$10\,mm beam specimen (right). The specimen is supported at a span of \SI{80}{\milli\metre} and loaded at midpoint until failure.}
\label{fig:test_setup}
\end{figure}

The support span is $L_s=80$~mm, distinct from the overall length $L_0=100$~mm (Fig.~\ref{fig:test_setup}, where the span is labelled $L$). From the peak force $F_{\mathrm{fail}}$ in newtons, the apparent failure stress, Dimensionless Ratio and force recovered from a predicted ratio are, respectively,
\begin{equation}
 \sigma_{\mathrm{fail}}=\frac{3F_{\mathrm{fail}}L_s}{2bh^2},\qquad
 \mathrm{DR}=\frac{\sigma_{\mathrm{fail}}}{\sigma_{\mathrm{ref}}},\qquad
 F_{\mathrm{pred}}=\widehat{\mathrm{DR}}\,\sigma_{\mathrm{ref}}\frac{2bh^2}{3L_s}.
 \label{eq:bending_relations}
\end{equation}
The fixture adapts three-point bending with an 8:1 span-to-depth ratio, departing from the usual 16:1 ASTM D790 reference~\cite{astm_d790}. Shear and contact effects warrant the term apparent bending response. Normalisation expresses relative response~\cite{gibson1997cellular}. The fixed references are PLA 65, PETG 63 and ABS 60~MPa, not batch-specific measurements. All dataset DR values fall below one; exceedances could reflect reference mismatch, processing differences or measurement error.

Changing dimensions can alter shell fraction, cell scale, anisotropy and contact effects, so the load conversion does not establish geometry transfer. A $+10\%$ reference-strength change reduces measured and required DR by 9.09\%; a $-10\%$ change increases both by 11.11\%. At fixed predicted DR, force changes by $\pm10\%$. Cancellation requires consistent DR rescaling and does not hold automatically for an unchanged checkpoint.

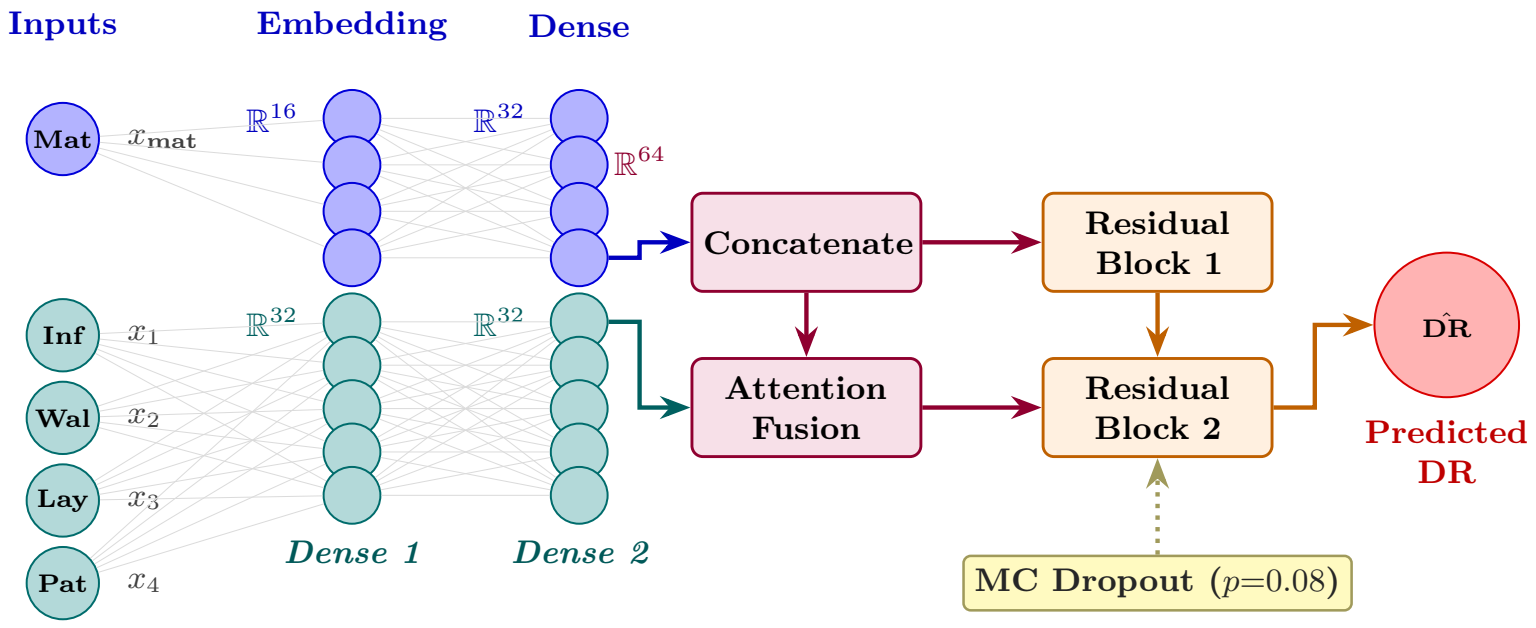
\begin{figure}[t]
\centering
\resizebox{0.88\textwidth}{!}{%
\begin{tikzpicture}[
 every node/.style={transform shape},
 neuron/.style={circle, draw=#1!85!black, fill=#1!30, minimum size=7mm,
 font=\scriptsize\bfseries, inner sep=0pt, line width=0.55pt},
 layer_label/.style={font=\small\bfseries, color=#1!75!black, text width=2.6cm, align=center},
 block_box/.style={rectangle, rounded corners=3pt, draw=#1!75!black, fill=#1!12,
 minimum width=2.2cm, minimum height=0.95cm, font=\small\bfseries,
 text centered, text width=2.0cm, align=center, line width=0.8pt},
 conn/.style={-, color=gray!28, line width=0.25pt},
 thick_conn/.style={-Stealth, color=#1!75!black, line width=1.2pt},
]
\begin{scope}[yshift=0.8cm]


\node[layer_label=blue] at (0, 5.1) {Inputs};
\node[layer_label=blue] at (2.8, 5.1) {Embedding};
\node[layer_label=blue] at (5.0, 5.1) {Dense};

\node[neuron=blue] (m1) at (0, 4.0) {Mat};
\node[font=\footnotesize\bfseries, color=black!75, right=0.15cm of m1] {$x_\text{mat}$};

\foreach \j in {1,...,4} {
 \node[neuron=blue, minimum size=5.5mm] (e\j) at (2.8, 4.65-\j*0.45) {};
}
\node[font=\footnotesize\bfseries, color=blue!75!black, left=0.12cm of e1] {$\mathbb{R}^{16}$};

\foreach \j in {1,...,4} {
 \node[neuron=blue, minimum size=5.5mm] (md\j) at (5.0, 4.65-\j*0.45) {};
}
\node[font=\footnotesize\bfseries, color=blue!75!black, left=0.12cm of md1] {$\mathbb{R}^{32}$};

\foreach \j in {1,...,4} { \draw[conn] (m1) -- (e\j); }
\foreach \i in {1,...,4} {
 \foreach \j in {1,...,4} { \draw[conn] (e\i) -- (md\j); }
}

\foreach \i/\lab/\sym/\yy in {1/Inf/$x_1$/2.1, 2/Wal/$x_2$/1.3, 3/Lay/$x_3$/0.5, 4/Pat/$x_4$/-0.3} {
 \node[neuron=teal] (c\i) at (0, \yy) {\lab};
 \node[font=\footnotesize\bfseries, color=black!75, right=0.15cm of c\i] {\sym};
}

\node[font=\footnotesize\bfseries\itshape, color=teal!70!black] at (2.8, 0.0) {Dense 1};
\node[font=\footnotesize\bfseries\itshape, color=teal!70!black] at (5.0, 0.0) {Dense 2};

\foreach \j in {1,...,5} {
 \node[neuron=teal, minimum size=5.5mm] (d1\j) at (2.8, 2.65-\j*0.42) {};
}
\node[font=\footnotesize\bfseries, color=teal!75!black, left=0.12cm of d11] {$\mathbb{R}^{32}$};

\foreach \j in {1,...,5} {
 \node[neuron=teal, minimum size=5.5mm] (d2\j) at (5.0, 2.65-\j*0.42) {};
}
\node[font=\footnotesize\bfseries, color=teal!75!black, left=0.12cm of d21] {$\mathbb{R}^{32}$};

\foreach \i in {1,...,4} {
 \foreach \j in {1,...,5} { \draw[conn] (c\i) -- (d1\j); }
}
\foreach \i in {1,...,5} {
 \foreach \j in {1,...,5} { \draw[conn] (d1\i) -- (d2\j); }
}

\node[block_box=purple] (concat) at (7.2, 3.0) {Concatenate};
\node[font=\footnotesize\bfseries, color=purple!75!black, above left=0.05cm and 0.12cm of concat] {$\mathbb{R}^{64}$};

\node[block_box=purple] (attn) at (7.2, 1.4) {Attention\\Fusion};

\draw[thick_conn=blue]
  (md4.east) -- ++(0.3,0) |- (concat.west);
\draw[thick_conn=teal]
  (d21.east) -- ++(0.3,0) |- (attn.west);
\draw[thick_conn=purple] (concat) -- (attn);

\node[block_box=orange] (res1) at (10.6, 3.0) {Residual\\Block 1};
\node[block_box=orange] (res2) at (10.6, 1.4) {Residual\\Block 2};

\draw[thick_conn=purple] (concat.east) -- (res1.west);
\draw[thick_conn=purple] (attn.east) -- (res2.west);
\draw[thick_conn=orange] (res1.south) -- (res2.north);

\node[neuron=red, minimum size=14mm] (output) at (13.4, 2.2) {$\hat{\text{DR}}$};
\node[font=\small\bfseries, color=red!75!black, below=0.10cm of output, text width=1.6cm, align=center] {Predicted\\DR};

\draw[thick_conn=orange] (res2.east) -- ++(0.4,0) |- (output.west);

\node[font=\footnotesize\bfseries, color=black!85, fill=yellow!30, rounded corners=2pt,
 draw=yellow!55!black, inner sep=3pt, line width=0.7pt] (mc) at (10.6, -0.3)
 {MC Dropout ($p{=}0.08$)};
\draw[-Stealth, dotted, color=yellow!55!black, line width=1.2pt] (mc.north) -- (res2.south);

\end{scope}

\end{tikzpicture}}
\caption{IntentNet architecture: neuron-level view of the forward model. The material embedding branch (blue, top) maps the categorical material to a learned $\mathbb{R}^{16}$ representation followed by an $\mathbb{R}^{32}$ projection; the continuous-feature branch (teal, bottom) lifts the slicing parameters through two dense layers; both streams meet at the attention-fusion block (purple) and pass through two GELU residual blocks with MC-Dropout (yellow) before the scalar DR head.}
\label{fig:architecture}
\end{figure}

\subsection{IntentNet Forward Model}
\label{sec:architecture}
Material and pattern each use a 16-dimensional embedding projected to width 64. Standardised infill, walls and layer height, concatenated with embeddings of the nearest search-grid levels, form a third 64-dimensional token. Learned positions and a two-layer, four-head Pre-LN Transformer use feed-forward width 256 and GELU~\cite{vaswani2017attention}. Mean pooling and a direct token-fusion skip feed two residual blocks and a scalar head:
\begin{equation}
 \overline{\mathbf h}=\frac13\sum_{j=1}^3
 [\mathrm{Encoder}([\mathbf t_m;\mathbf t_p;\mathbf t_c]+\mathbf P)]_j,
 \quad \widehat{\mathrm{DR}}=\mathrm{Head}(\overline{\mathbf h}+\mathbf u).
 \label{eq:intentnet}
\end{equation}
Here $\mathbf u$ is the fusion-skip projection of the concatenated input tokens; Head includes the residual blocks. The model has 156,869 parameters and dropout $p=0.02$, retained at inference to estimate prediction spread~\cite{gal2016dropout}. Figure~\ref{fig:architecture} is the original conceptual schematic; its branch dimensions, fusion and dropout labels differ from this encoder. MC-Dropout spread is distinct from a test-metric confidence interval.

\subsection{Inverse Search and Material Estimate}
\label{sec:inverse}
For a target mass-equivalent load $m^*$ in kilograms, the target force is $m^*g$, with $g=9.81$~m/s$^2$. Given material and $(L_s,b,h)$, the required response is
\begin{equation}
 \mathrm{DR}_{\mathrm{req}}=
 \gamma\,\frac{3m^*gL_s}{2bh^2\sigma_{\mathrm{ref}}},\qquad\gamma=1.10.
 \label{eq:dr_required}
\end{equation}
Algorithm~\ref{alg:inverse} evaluates 66 settings per material and layer height using 30 MC-Dropout passes. The 10\% margin is nominal; prediction spread is reported separately from the mean-based feasibility filter.

For flat-printed beams, let $t=wd$ be the perimeter thickness, where $w$ is wall count and $d=0.4$~mm is the nominal extrusion width. With three top and three bottom layers of height $\ell$, a non-overlapping volume estimate is
\begin{equation}
 \begin{split}
 A_i&=(L_0-2t)_+(b-2t)_+,\qquad h_i=(h-6\ell)_+,\\
 V_{\mathrm{solid}}&=L_0bh-A_i h_i,\qquad
 V_{\mathrm{est}}=V_{\mathrm{solid}}+\frac{i}{100}A_i h_i,
 \end{split}
 \label{eq:cost}
\end{equation}
where $(x)_+=\max(x,0)$ and $i$ is infill percentage. This counts perimeter walls and solid skins once, with sparse infill only in the remaining interior. At 100\% infill, $V_{\mathrm{est}}=L_0bh$, independent of wall count.

At fixed filament density and unit price, lower $V_{\mathrm{est}}$ means lower estimated material cost. Pattern-specific toolpaths and overlap are omitted, so patterns at equal infill and walls receive equal estimates. Calibration requires slicer output or measured mass.

\begin{algorithm}[htbp]
\caption{IntentNet Inverse Recommendation}
\label{alg:inverse}
\small
\begin{algorithmic}[1]
\REQUIRE Target $m^*$ (kg), material $m$, $(L_0,L_s,b,h)$ (mm), layer height $\ell$, margin $\gamma=1.10$, passes $T=30$, top-$N$
\ENSURE Ranked settings and a flag indicating whether the target is met
\STATE Compute $\mathrm{DR}_{\mathrm{req}}$ using Eq.~\ref{eq:dr_required}; initialise $\mathcal C=\emptyset$
\FOR{each $(i,w,p)\in\{5,10,20,\ldots,100\}\times\{2,4,6\}\times\{\mathrm{Honeycomb},\mathrm{Triangle}\}$}
\STATE $\hat\mu,\hat\sigma\leftarrow\mathrm{MC\mbox{-}Dropout}(f_\theta,m,p,[i,w,\ell],T)$
\STATE Compute $V_{\mathrm{est}}$ using Eq.~\ref{eq:cost}, with $d=0.4$~mm
\STATE Append $(i,w,p,\hat\mu,\hat\sigma,V_{\mathrm{est}})$ to $\mathcal C$
\ENDFOR
\STATE $\mathcal L\leftarrow\{c\in\mathcal C:c.\hat\mu\geq\mathrm{DR}_{\mathrm{req}}\}$
\IF{$\mathcal L\ne\emptyset$}
\STATE Sort $\mathcal L$ by $V_{\mathrm{est}}$ ascending; return top-$N$, feasible
\ELSE
\STATE Sort $\mathcal C$ by $|\hat\mu-\mathrm{DR}_{\mathrm{req}}|$; return top-$N$, infeasible
\ENDIF
\end{algorithmic}
\end{algorithm}

\section{Experimental Protocol and Evaluation}
\label{sec:experiments}
\subsection{Physical Testing and Replication}
The custom fixture applied a central load at a reported displacement rate of approximately 2~mm/min over an 80~mm span. Two separate prints were tested to failure per condition; the measured response was $\bar F=(F_1+F_2)/2$.

Flat orientation was held fixed~\cite{ahn2002anisotropic,popescu2018fdm}. Reported nozzle temperatures were 200--210$^\circ$C (PLA), 230--240$^\circ$C (PETG) and 240--250$^\circ$C (ABS), with respective bed temperatures of 60, 80 and 100$^\circ$C. Sensor capacity, calibration uncertainty, roller dimensions and conditioning remain insufficiently documented for full reproduction. Force normalisation does not remove these sources of uncertainty.

Each pair yields one model data point. The CSV repetition field cannot recover variability between the original prints. Across all rows, force ranges from 228.61 to 1470.70~N and DR from 0.1055 to 0.7353; these are not physical-only extrema.

\subsection{Training and Test Protocol}
\label{sec:evaluation}
The prescribed split shuffles the 772 records using NumPy seed 7, producing 540 training, 116 validation and 116 test rows. It is not a stratified or grouped split. The test partition contains 41 PLA, 44 PETG and 31 ABS rows, including 83 main-subset and 33 layer-height-subset records. Of its 116 rows, 110 share an identical five-input configuration with a training row. Augmented records can also share measured parents across partitions. Thus the reported scores characterise a record-level evaluation of the expanded table, not independent generalisation to unseen physical configurations.

Eight IntentNet configurations varying seed, dropout, optimisation and loss settings were ranked only on the validation partition; the test partition was evaluated once after selection. A composite of validation MAE, RMSE, MAPE and $1-R^2$, normalised by Random-Forest values, selected seed 19 at epoch 190. The selected run uses AdamW ($5\times10^{-4}$ learning rate, $10^{-6}$ weight decay), batch size 32, dropout 0.02, smooth-$L_1$ threshold 0.03 and a 0.015-weighted relative-error term. Cosine warm restarts start at 30 epochs; early-stopping patience is 90. Preprocessing means are $(50.35,3.53,0.195)$ and standard deviations $(30.50,1.66,0.024)$.

Baselines use one-hot material/pattern variables and the same standardised numerical inputs. SVR uses RBF, $C=10$, $\epsilon=0.01$; Random Forest uses 200 depth-8 trees; the MLP widths are 128 and 64. Seeds are 42 for Forest/MLP. The reproduced environment used Python 3.14, NumPy 2.4.4, PyTorch 2.11.0 and scikit-learn 1.8.0.

\section{Results and Discussion}
\label{sec:results}
\subsection{Expanded-Data Response}
\label{sec:dataset_characteristics}
\begin{figure}[t]
 \centering
 \includegraphics[width=0.95\textwidth]{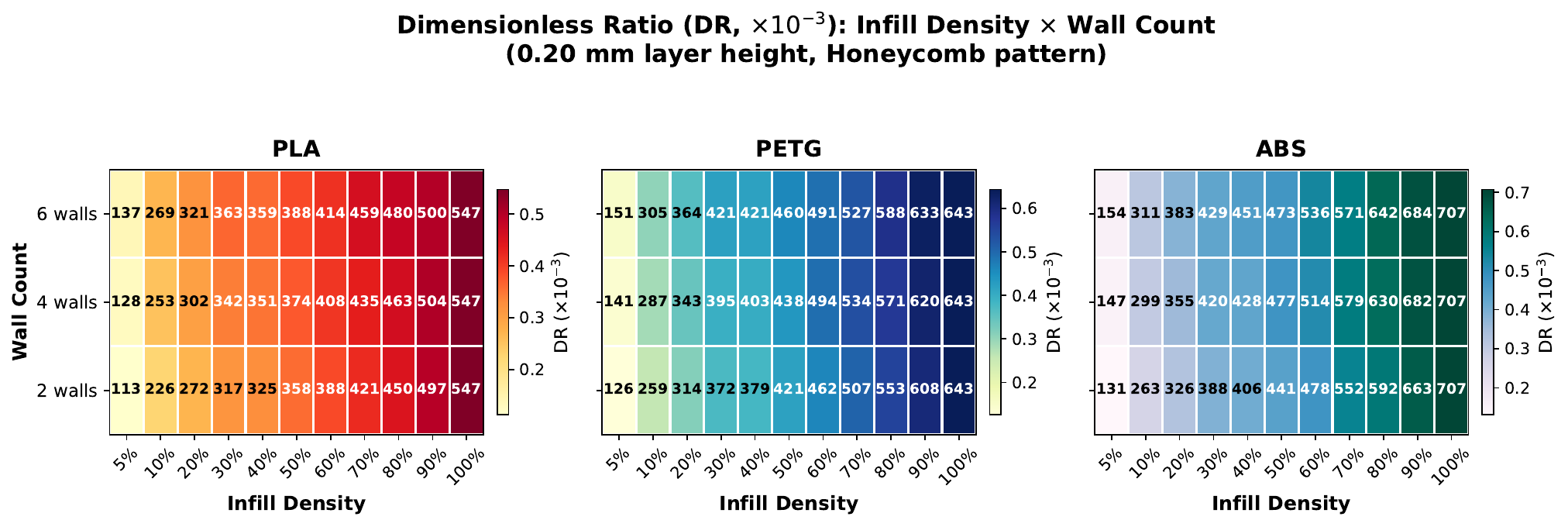}
 \caption{Dimensionless Ratio (DR) heatmap across infill density (5--100\%) and wall count (2, 4, 6) for PLA, PETG, and ABS. Honeycomb pattern, 0.20~mm layer height. Higher DR indicates greater structural efficiency relative to the bulk material.}
 \label{fig:heatmap}
\end{figure}

Figure~\ref{fig:heatmap} retains the original Honeycomb, 0.20~mm heatmap of the expanded table. Cell labels show $1000\,\mathrm{DR}$ (113 means DR 0.113); colour-bar ticks are unscaled DR, despite the multiplier printed beside them. Each material has its own colour range. At 100\% infill, the plotting procedure pools values across wall counts and displays that mean in all three rows; the apparent equality there is imposed by aggregation, not independent experimental agreement. Elsewhere the cells average matching records. DR generally rises with infill, with local departures from monotonicity.

\subsection{Forward-Surrogate Comparison}
IntentNet leads every reported metric in the reproduced evaluation (Table~\ref{tab:baselines}): DR MAE 0.0070, RMSE 0.0091, $R^2=0.9952$ and MAPE 1.69\%, with load MAE 14.66~N (1.49~kg mass-equivalent). Random Forest is closest at DR MAE 0.0077 and MAPE 1.83\%. These scores describe the expanded dataset's record-level split. Performance on independently held-out physical configurations and other beam geometries remains to be established.

\begin{table}[t]
\centering
\caption{Saved record-level evaluation on the expanded dataset ($N=116$). DR errors are dimensionless; load errors are in newtons. $R^2$ is labelled separately because material-dependent rescaling can change the pooled score. Lower MAPE is better; IntentNet's 1.69\% means a 1.69\% mean absolute relative prediction error.}
\label{tab:baselines}
\small
\setlength{\tabcolsep}{3pt}
\begin{tabular}{lrrrrr}
\toprule
& Linear & SVR & Forest & MLP & IntentNet\\
\midrule
DR MAE & 0.0249 & 0.0130 & 0.0077 & 0.0085 & \textbf{0.0070}\\
DR RMSE & 0.0347 & 0.0195 & 0.0098 & 0.0113 & \textbf{0.0091}\\
DR $R^2$ & 0.9298 & 0.9780 & 0.9944 & 0.9925 & \textbf{0.9952}\\
Load MAE & 52.47 & 27.21 & 16.13 & 17.73 & \textbf{14.66}\\
Load RMSE & 73.06 & 40.46 & 20.42 & 23.70 & \textbf{18.97}\\
Load $R^2$ & 0.9253 & 0.9771 & 0.9942 & 0.9921 & \textbf{0.9950}\\
MAPE (\% error) & 8.16 & 4.23 & 1.83 & 2.31 & \textbf{1.69}\\
Size & 9 coeff. & kernel & 200 trees & 9,473 & 156,869\\
\bottomrule
\end{tabular}
\end{table}

The MLP uses about one sixteenth of IntentNet's parameters and Random Forest remains competitive. Fifty MC-Dropout passes give mean DR spread 0.01220; this is not a metric confidence interval.

\subsection{Layer-Height Sensitivity}
The layer-height subset comprises 180 rows: three materials, five infill levels, Honeycomb pattern, two walls, four layer heights and three records per combination. Its current test partition contains 33 rows. Pattern and wall count are fixed in this subset; material and infill are not.

Across 20 seeded permutations, the mean decrease in $R^2$ is $0.00529\pm0.00391$ (sample standard deviation), indicating low model sensitivity on this subset, not negligible physical influence. Measured/augmented membership is unavailable, so this finding does not justify choosing layer height freely for other parts or processing conditions.

\subsection{Recommendation Example and Validation Scope}
\label{sec:recommendation}
Figure~\ref{fig:cli_demo} retains the original CLI example: four rows appear under a five-result header, and its legacy cost values were not regenerated with the improved checkpoint or Eq.~\ref{eq:cost}. For its PLA, 0.20~mm, 50~kg reference-beam input, Eq.~\ref{eq:dr_required} gives $\mathrm{DR}_{\mathrm{req}}\approx0.2490$ with the 10\% margin. The reported 58.0~kg candidate is a prediction, not a separate recommendation trial.

Equation~\ref{eq:cost} gives $13{,}398.94$~mm$^3$ for that setting versus $14{,}164.89$~mm$^3$ for an illustrative three-wall comparator, a 5.41\% estimated-volume reduction. These are geometric estimates, not measurements. Paired tests provide development data and the row holdout evaluates the expanded table; end-to-end validation should instead withhold measured configurations before augmentation and compare achieved loads, including failures, against interpolation, a named slicer profile and practitioner settings.

\begin{figure}[t]
\centering
\begin{lstlisting}[basicstyle=\ttfamily\footnotesize\selectfont\scriptsize, frame=single, framesep=3pt,
  backgroundcolor=\color{gray!4}, columns=fullflexible, keepspaces=true,
  xleftmargin=3pt, xrightmargin=3pt, aboveskip=1pt, belowskip=1pt]
$ python recommend.py
  Material (PLA / PETG / ABS) [PLA]: PLA
  Target failure load (kg):          50
  Support span / width / height:     80 / 40 / 10
  Layer height (mm) [0.2]:           0.2

  Found 5 configuration(s) meeting 50.0 kg for PLA:
   #   Infill  Walls  Pattern    Pred(kg)   DR     DR_req  Cost
   1    20%      2    Honeycomb    58.0   0.2625  0.2490  14758
   2    20%      2    Triangle     57.1   0.2584  0.2490  14758
   3    30%      2    Honeycomb    65.2   0.2950  0.2490  18138
   4    10%      4    Honeycomb    56.2   0.2543  0.2490  19238

  Best (lowest filament use): PLA, 20% infill, 2 walls, Honeycomb
  Predicted load: 58.0 kg  (margin: +8.0 kg)
\end{lstlisting}
\caption{Representative IntentNet CLI session: a designer specifies material and beam geometry along with a target failure load (50~kg here); the inverse module returns ranked, filament-efficient slicing configurations.}
\label{fig:cli_demo}
\end{figure}

\noindent\textbf{Deployment pathway.} Cura's Python interface can connect this search to the slicer~\cite{ultimaker_cura,ultimaker_cura_github}. Given material, reference-beam geometry and target load, it can enumerate the grid and write selected settings before G-code generation. Ranked alternatives should remain visible with predicted load, margin, spread and tested geometry, making each recommendation traceable. This is a deployment route, not additional physical evidence.

\section{Conclusion}
\label{sec:conclusion}
IntentNet connects a bending-load requirement to FDM settings through a normalised response and grid search. The campaign comprises 256 specimens yielding 128 paired means. On the expanded dataset's random record-level test partition, the selected model yielded a DR $R^2$ of 0.9952 and a DR MAPE of 1.69\%, with the best scores among the four baselines on that partition. Both specification errors cost material and time: an under-specified part fails and must be reprinted, losing the whole build, while an over-specified one consumes filament and machine hours it never needed. Matching settings to the load actually required removes both, so the recommendation that saves material also saves printing and reprint time.

The demonstration uses one flat-printed rectangular beam. Broader validation-only tuning, grouped physical holdouts, slicer/mass calibration, recovery of paired-load variance and model compression are the next steps. Other dimensions and non-beam parts require further testing.

\bibliographystyle{splncs04}
\bibliography{references}
\end{document}